\documentclass[sigconf]{acmart}
\usepackage[normalem]{ulem}
\graphicspath{{./figs/}}

\usepackage{algpseudocode}
\usepackage{algorithm}
\usepackage[subrefformat=parens,labelformat=parens]{subfig}
\usepackage{courier}
\usepackage{threeparttable}
\usepackage{makecell}
\usepackage{cleveref}
\crefformat{lstlisting}{Code~#2#1#3}
\crefname{lstlisting}{Code}{Codes}
\usepackage{enumerate}
\usepackage{multirow}
\usepackage{bm}
\usepackage{pifont}
\usepackage{circledsteps}
\usepackage{lstlinebgrd}
\usepackage{listings}
\usepackage{seqsplit}

\definecolor{codegreen}{rgb}{0,0.6,0}
\definecolor{codegray}{rgb}{0.5,0.5,0.5}
\definecolor{codepurple}{rgb}{0.58,0,0.82}
\definecolor{codered}{rgb}{0.8,0.12,0.12}
\definecolor{codeblack}{rgb}{0.15,0.15,0.15}
\definecolor{backcolour}{rgb}{0.95,0.95,0.92}
\definecolor{highlightcolor}{rgb}{0.98,0.88,0.8}
\definecolor{highlightcolor2}{rgb}{0.85,0.75,0.95}

\lstdefinestyle{mystyle}{
    basicstyle = \ttfamily\scriptsize,
    showspaces = false,
    showstringspaces = false,
    showtabs = false,
    tabsize = 2,
    breaklines = true,
    rulecolor = \color{black},
    keywordstyle = \color{blue}\bfseries,
    keywords = {if,else,for,while,return,int,float,double,void},
    commentstyle = \color{codegreen},
    stringstyle = \color{codepurple},
    firstnumber = 1,
    stepnumber = 1,
    numbers = left,
    numbersep = 5pt,
    numberstyle = \tiny\color{codegray},
    language = C++,
    morekeywords = [2]{__global__, __device__, __host__, blockIdx, gridDim,
        threadIdx
    },
    keywordstyle = [2]{\color{codered}\bfseries},
    morekeywords = [3]{cudaSetMode, cudaGPCGList, cudaGetGPCGs, cudaGPCG,
        cudaMallocOnGPCG, cudaPipeGraph_t, cudaPipeGraphCreate, cudaPipeGraphAddNode,
        cudaPipeGraphExec_t, cudaPipeGraphInstantiate, cudaPipeGraphLaunch
    },
    keywordstyle = [3]{\color{codeblack}\bfseries},
    sensitive = true,
    morecomment = [l][\color{codegreen}]{//},
    morecomment = [s][\color{codegreen}]{/*}{*/},
    moredelim = **[is][\color{codeblack}\bfseries]{@!}{!@},
    aboveskip = 2pt,
    belowskip = 2pt,
}

\usepackage{etoolbox}

\AtBeginDocument{%
  \setlength{\belowdisplayskip}{4pt}%
  \setlength{\belowdisplayshortskip}{4pt}%
  \setlength{\abovedisplayskip}{4pt}%
  \setlength{\abovedisplayshortskip}{4pt}%
  \setlength{\textfloatsep}{6pt plus 2pt minus 2pt}%
  \setlength{\floatsep}{6pt plus 2pt minus 2pt}%
  \setlength{\dbltextfloatsep}{6pt plus 2pt minus 2pt}%
  \setlength{\dblfloatsep}{6pt plus 2pt minus 2pt}%
  \setlength{\intextsep}{6pt plus 2pt minus 2pt}%
  \setlength{\abovecaptionskip}{4pt}%
  \setlength{\belowcaptionskip}{3pt}%
  \setlength{\columnsep}{16pt}%
}

\usepackage{paralist}
\usepackage{mathtools}
\graphicspath{{./figs/}}
\DeclareMathAlphabet\mathbfcal{OMS}{cmsy}{b}{n}
\newcommand{\etal}{\textit{et al.}}
\newcommand{\myC}{\mathcal{C}}

\AtBeginDocument{%
  }

\setcopyright{none} 
\begin{document}

\title{
    MOCHA: Modeling and Optimization of Carbon for Hybrid-Bonded LLM Accelerators}

\author{Hongbang Wu}
\affiliation{%
  \department{Department of Electronic and Computer Engineering}
  \institution{The Hong Kong University of Science and Technology}
  \city{Hong Kong}
  \country{Hong Kong}
}
\email{hwudi@connect.ust.hk}

\author{Yuan Xie}
\affiliation{%
  \department{Department of Electronic and Computer Engineering}
  \institution{The Hong Kong University of Science and Technology}
  \city{Hong Kong}
  \country{Hong Kong}
}
\email{yuanxie@ust.hk}

\author{Chen Bai}
\authornote{Corresponding authors.}
\affiliation{%
  \department{Institute of Systems for Advanced Computing at Fudan University (FiSAC)}
  \institution{Fudan University}
  \city{Shanghai}
  \country{China}
}
\email{cbai@fudan.edu.cn}

\author{Wei Zhang}
\authornotemark[1]
\affiliation{%
  \department{Department of Electronic and Computer Engineering}
  \institution{The Hong Kong University of Science and Technology}
  \city{Hong Kong}
  \country{Hong Kong}
}
\email{eeweiz@ust.hk}

\renewcommand{\shortauthors}{Wu et al.}




\begin{abstract}

The rapid proliferation of Large Language Models (LLMs) imposes unprecedented demands on LLM accelerators, contributing to a growing share of global environmental footprints.
While emerging hybrid bonding technologies offer a promising pathway toward high-bandwidth, energy-efficient computing, their end-to-end environmental impact remains poorly understood. 
To address this gap, we present MOCHA, the first lifecycle carbon modeling framework designed specifically for hybrid-bonded LLM accelerators, spanning from manufacturing (embodied carbon) to deployment (operational carbon).
MOCHA enables embodied carbon estimation across diverse stacking flows and package designs, while incorporating a stage-aware operational power model to capture power variations across prefill and decode phases.
Our evaluations demonstrate that 3D chiplet designs reduce embodied carbon by up to 39.8$\%$ compared to monolithic design under identical stacking flow. 
Furthermore, carbon-efficient architectural optimizations improve the Total Carbon Delay Product (tCDP) by 1.53$\times$ for short-sequence workloads and 5.28$\times$ for long-sequence workloads.
\end{abstract}



\keywords{Sustainable Computing, Large Language Model, Hybrid Bonding}

\maketitle

\section{Introduction}
\label{sec:introduction}

Inference with large language models (LLMs) is transforming the global landscape through increasingly sophisticated AI capabilities~\cite{Sys-2022MLSys-Sustainable-AI}.
These advancements enable diverse applications ranging from high-quality short video generation~\cite{Misc-ByteDance-Seedance-2.0} to efficient autonomous personal assistants~\cite{Misc-OpenClaw}.
However, this rapid AI adoption comes with significant environmental costs, as greenhouse gas (GHG) emissions from AI infrastructure threaten the sustainability of these developments.

AI data centers currently account for approximately 3\% of the world's carbon footprint (CFP).
This equals the aviation industry's contribution and exhibits a concerning 10\% annual growth trend~\cite{Misc-ICT-Carbon,Misc-Aviation-CO2,DCNN2026Carbon}.
This carbon footprint comprises two primary components, \textit{i.e.},~embodied carbon and operational carbon.
Embodied carbon encompasses emissions generated during chip manufacturing processes, including electricity consumption, GHG emissions, and material production~\cite{Arch-2022ISCA-ACT}.
Conversely, operational carbon arises from electricity consumption during chip operation.
It is determined by the electrical energy consumed and the regional grid carbon intensity.
The electrical energy is computed by integrating the chip's operational power over its runtime.
The grid carbon intensity represents the carbon dioxide equivalent emissions per unit of electricity.
As regional grid continue to decarbonize, embodied carbon has emerged as the dominant contributor to chip's life-cycle carbon impact~\cite{Arch-2021HPCA-Chasing-Carbon}.
This shift is particularly critical for emerging LLM accelerators.
They increasingly depend on novel architectures and advanced manufacturing technologies.
Consequently, accurate quantification of these accelerators' environmental impact is essential to determine whether computing powered by next-generation chips can be truly sustainable.

\begin{figure*}[!tb]
    \begin{minipage}{0.98\textwidth}
        \centering
        \subfloat[]{
            \includegraphics[width=0.275\textwidth]{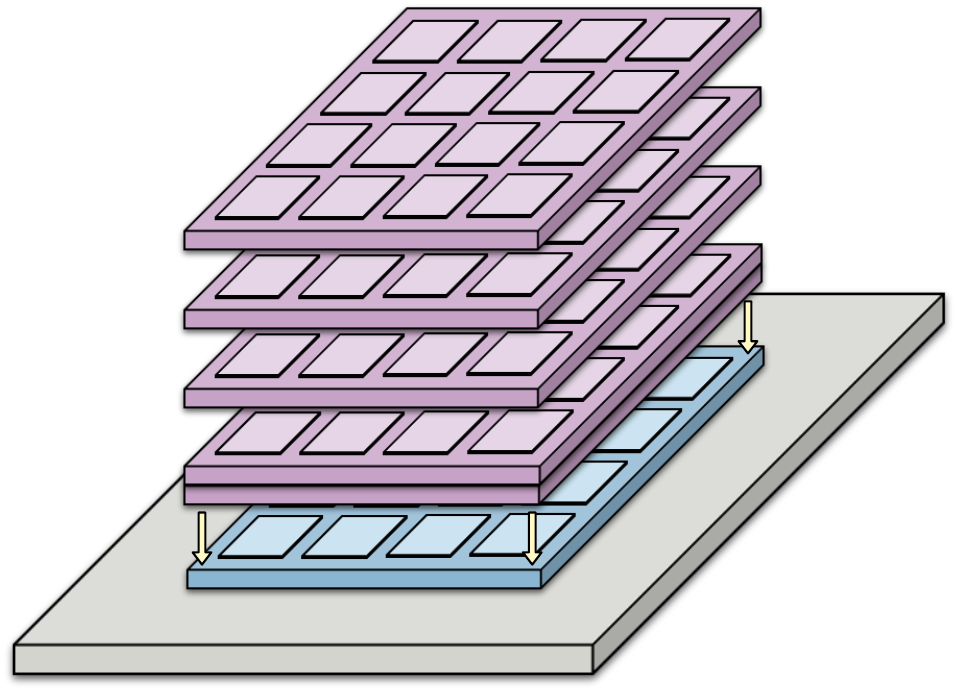}
            \label{fig:monolithic-design}
        }
        \subfloat[]{
            \includegraphics[width=0.275\textwidth]{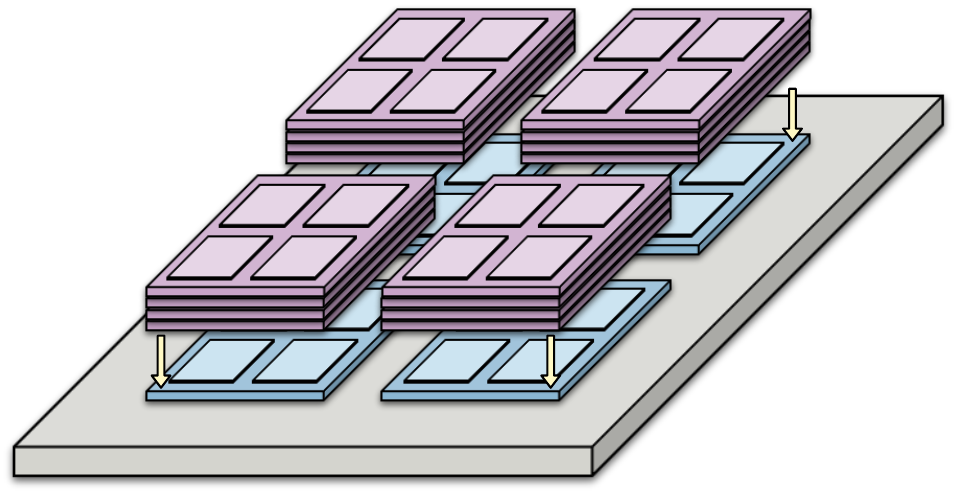}
            \label{fig:3d-design}
        }
        \subfloat[]{
            \includegraphics[width=0.45\textwidth]{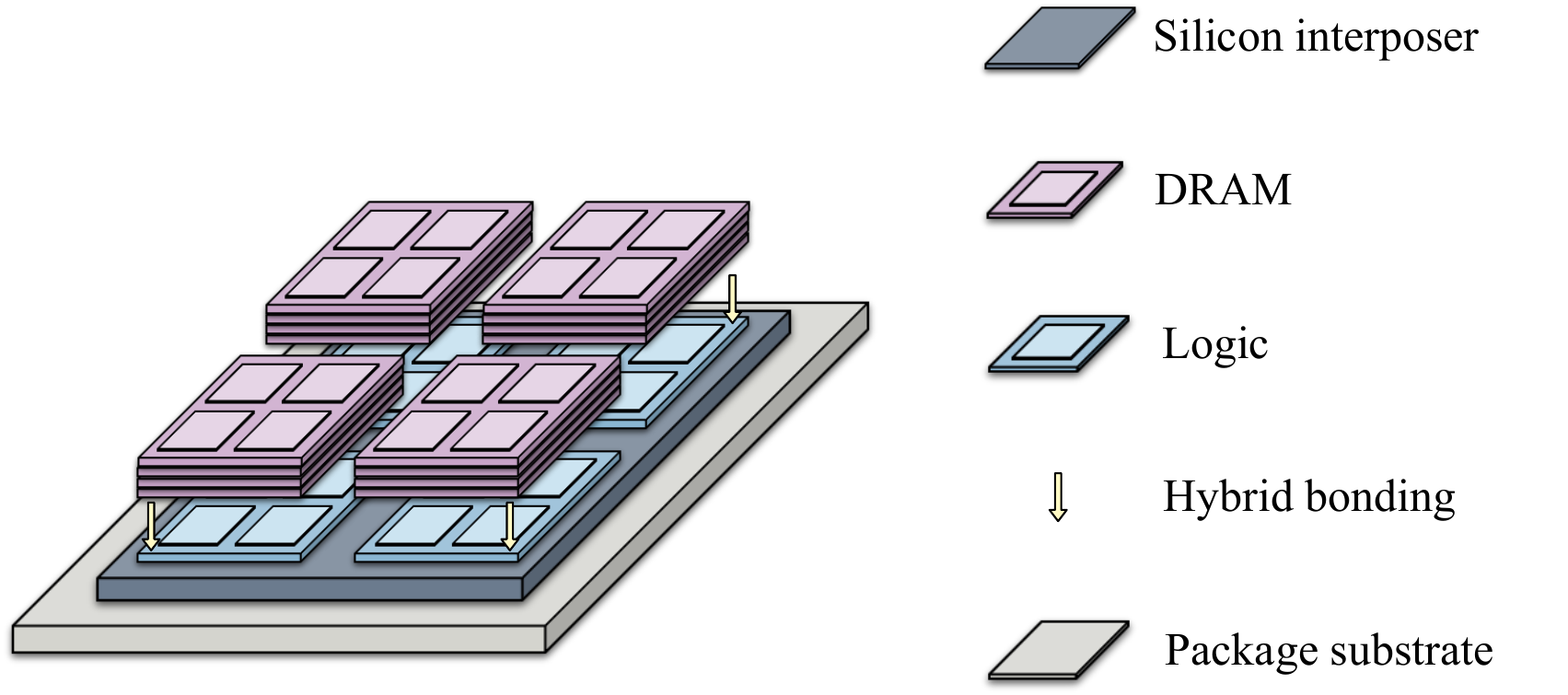}
            \label{fig:3.5d-design}
        }
        \caption{
            Overview of the 3D-stacked LLM accelerator landscape across different package designs.
            (a) monolithic design, with DRAM layers stacked directly on the logic die.
            (b) 3D chiplet design derived from the monolithic baseline.
            (c) 3.5D Chiplet design, which further integrates the stacked chiplets via a silicon interposer (CoWoS) or bridge (EMIB). Fig. 1(c) specifically illustrates the 3.5D CoWoS design.
        }
        \label{fig:3d-accelerator}
    \end{minipage}
\end{figure*}

A plethora of methods have been proposed to address carbon modeling challenges.
Gupta~\etal~\cite{Arch-2022ISCA-ACT} proposed ACT, an architectural carbon modeling tool for mobile-scale systems.
Subsequent work~\cite{Arch-2023HotCarbon-ACT} characterized the carbon footprint of accelerators for AI and XR applications, while Sudarshan~\etal~\cite{Arch-2024HPCA-ECO-Chip} developed ECO-CHIP to estimate carbon emissions from chiplet-based architectures.
Recently, major industry players have conducted comprehensive assessments.
Google analyzed five generations of tensor processing units (TPU) via life-cycle assessment (LCA), and NVIDIA released the sustainability report for their Blackwell GPUs~\cite{Arch-2025Micro-TPU-LCA,Misc-NVIDIA-Sustainability-Fiscal-Year}.
These efforts establish methodologies for predicting the carbon footprint of emerging hardware or characterize existing commercial designs.
Nevertheless, they do not support the next generation of hybrid-bonded LLM accelerators expected to enter high-volume manufacturing in the near future.

The emergence of hybrid-bonded LLM accelerators, particularly architectures with multiple DRAM dies stacked directly on a logic die (\Cref{fig:monolithic-design}), is driven by the growing memory bandwidth demand of the LLM decode phase.
Next-generation killer applications like OpenClaw~\cite{Misc-OpenClaw} generate substantial token output during inference.
This demand places severe pressure on memory bandwidth.
State-of-the-art commercial designs employ high-bandwidth memory (HBM) integrated with logic dies through Chip-on-Wafer-on-Substrate (CoWoS) packaging~\cite{Fab-2021ECTC-CoWoS,Arch-2023Micro-NVIDIA-H100,Arch-2024ISCA-AMD-EHP}.
For instance, the NVIDIA Blackwell GPU integrates eight HBM3E stacks across two reticles to achieve 8 TB/s bandwidth~\cite{Misc-JEDEC-HBM3E}.
Even so, 3D-stacked DRAM enabled by hybrid bonding still offers higher bandwidth density and better energy efficiency than contemporary HBM solutions.
This advantage stems from two primary factors.
First, the hybrid bonding size and pitch can be 5$\times$ smaller than HBM microbumps.
This enables significantly higher wire count, wider memory-logic data bus width, and consequently larger total bandwidth~\cite{Arch-2022ISSCC-DAMO-PNM}.
Second, direct stacking reduces interconnect distance between DRAM and compute units from millimeters in CoWoS packages to several micrometers~\cite{Fab-2024IEDM-3D-Chiplet,Arch-2023VLSITechandCir-Stacked-eDRAM}.
This order-of-magnitude reduction translates to substantially lower gate-to-gate latency and improved energy efficiency~\cite{Arch-2023VLSITechandCir-Stacked-eDRAM}.

Yet, a comprehensive sustainability analysis of DRAM-on-logic LLM accelerators faces three fundamental challenges that existing methods do not address.
First, prior carbon modeling approaches such as 3D-Carbon~\cite{Arch-2024DAC-3D-Carbon} focus on logic-on-logic stacking.
As a result, they cannot capture the distinct yield characteristics of DRAM-on-logic integration.
In heterogeneous stacks, a defective bottom logic die renders the entire assembly unusable, but existing methods do not account for this yield dependency in their carbon calculations.
Current mathematical formulations systematically underestimate the carbon penalty of the stacking process.
They fail to account for the wasted embodied carbon of the newly bonded top die when bonding fails.
Second, current carbon models~\cite{Arch-2024DAC-3D-Carbon, Arch-2024HPCA-ECO-Chip} estimate the embodied carbon of hybrid bonding by applying uniform bonding carbon (or energy) parameters across different 3D stacking flows.
This abstraction is insufficient, as manufacturing throughput and bonding processes vary substantially among DoD, WoW and DoW stacking~\cite{Fab-2024SemiAnalyis-BondingProcess}, resulting in different equipment operating times and process energy consumption. 
These differences lead to distinct embodied carbon overheads for hybrid bonding that existing frameworks fail to capture.
Third, previous operational carbon models rely on overly coarse power estimation.
Consequently, they fail to capture the chiplet-to-chiplet communication overhead during the LLM prefill and decode stages.

To bridge these gaps, we introduce MOCHA, an end-to-end carbon modeling framework for hybrid-bonded LLM accelerators that quantifies both embodied and operational carbon.
MOCHA computes total embodied carbon through a two-stage process.
First, it derives the embodied carbon footprint for individual dies and bonding, explicitly capturing the bonding carbon variation across different stacking flows.
Second, it aggregates these discrete results with cumulative emissions from the specific bonding manufacturing flow to determine the total embodied carbon footprint. 
It also supports various package designs like 2.5D advanced packaging.
For operational carbon, MOCHA incorporates a stage-aware operational power model that accurately captures compute, memory, and the network-on-chip (NoC) overheads across LLM inference stages.
Our contributions are summarized as follows:
\begin{itemize}
    \item We present the first sustainability analysis of hybrid-bonded LLM accelerators, with a particular focus on architectures that use 3D-stacked DRAM.
    \item A stacking-flow-driven method is proposed to estimate the embodied carbon footprint of the hybrid bonding process.
    \item A stage-aware power model is introduced to evaluate operational power across LLM inference stages.
    \item Evaluations demonstrate that 3D chiplet designs reduce embodied carbon by up to 39.8\% compared to monolithic designs under the same stacking flow.
    \item We demonstrate carbon-efficient architectural optimizations through a comprehensive case study, improving the Total Carbon Delay Product (tCDP) by 1.53$\times$ for short input sequences and 5.28$\times$ for long input sequences across LLM workloads.
\end{itemize}


The remainder of this paper is organized as follows. Section~\ref{sec:preliminaries} introduces the preliminaries. Section~\ref{sec:framework} details the proposed MOCHA framework. Section~\ref{sec:experiments} presents the experimental setup and evaluates the hybrid-bonded LLM accelerators. 
Section~\ref{sec:case study} provides a case study across LLM workloads. 
Finally, Section~\ref{sec:conclu} concludes the paper.

\section{Preliminaries}
\label{sec:preliminaries}

In this section, Section~\ref{sec:llm_inference} provides an overview of LLM inference. 
Section~\ref{sec:chiplet_hb} reviews chiplet technologies and hybrid bonding.
Then, Section~\ref{sec:carbon_models} introduces existing carbon modeling frameworks.
Finally, Section~\ref{sec:power_models} discusses the challenges for operational power model.

\subsection{LLM Inference}
\label{sec:llm_inference}

LLM inference is characterized by two distinct phases: prefill and decoding. 
The prefill phase, processing input prompts in parallel, is typically compute-bound. 
In contrast, the decoding phase generates tokens autoregressively, necessitating the reloading of model parameters and the associated Key-Value cache (KV cache) for each step~\cite{Sys-2023MLSys-SP}. 
This characteristic renders decoding fundamentally memory bandwidth bound.
Moreover, the continued scaling of LLMs toward and longer context windows further exacerbates these challenges.
Longer input sequences substantially expand the KV cache.
As a result, memory bandwidth pressure becomes more severe.
At the same time, distributing such large models across multiple accelerators requires high-speed die-to-die communication to coordinate computation efficiently.

\subsection{Chiplet Technology and Hybrid Bonding}
\label{sec:chiplet_hb}



To overcome the severe yield limitations of large-area monolithic design (\Cref{fig:monolithic-design}), the industry has aggressively adopted chiplet-based designs. 
As depicted in \Cref{fig:3d-design}, the 3D chiplet design partitions the logic wafer and DRAM wafers into smaller chiplets.
To further improve chiplet-to-chiplet bandwidth, modern accelerators employ 3.5D design (\Cref{fig:3.5d-design})~\cite{Arch-2021ISCA-Chiplet,Fab-2016ECTC-EMIB}.
A 3.5D design extends conventional 3D design by incorporating 2.5D advanced packaging.

In this work, we evaluate two forms of 2.5D packaging techniques.
CoWoS uses a silicon interposer to provide dense interconnects among chiplets~\cite{Fab-2021ECTC-CoWoS}.
In contrast, embedded multi-die interconnect bridge (EMIB) places local silicon bridges at chiplet peripherals to reduce manufacturing cost~\cite{Fab-2016ECTC-EMIB}.

In 3D integration, hybrid bonding replaces traditional microbumps with bumpless interconnects~\cite{Fab-2019ECTC-SoIC}.
This bonding scheme lays the foundation for high bandwidth and low power consumption.
By eliminating solder joints, hybrid bonding enables finer bond pad pitch and smaller interconnect surface area. The finer pitch increases interconnect density, and the smaller surface area reduce parasitic capacitance.~\cite{Arch-2022ISSCC-DAMO-PNM}.
These advantages make it practical to stack DRAM directly on logic through hybrid bonding.
As a result, this integration enables much higher memory bandwidth and better energy efficiency per bit~\cite{Arch-2023VLSITechandCir-Stacked-eDRAM}.

Despite these benefits, existing models for hybrid bonding mainly focus on operational energy efficiency and thermal constraints~\cite{Arch-2026Arxiv-HW/SW,Arch-2025ICCAD-Tasa}.
They often overlook embodied carbon associated with manufacturing electricity use, GHG emissions, and material consumption.
A holistic framework is therefore needed to quantify total carbon across the life cycle and optimize the trade-off between performance and sustainability.

\begin{figure}[!tb]
  \centering
  \includegraphics[width=1\linewidth]{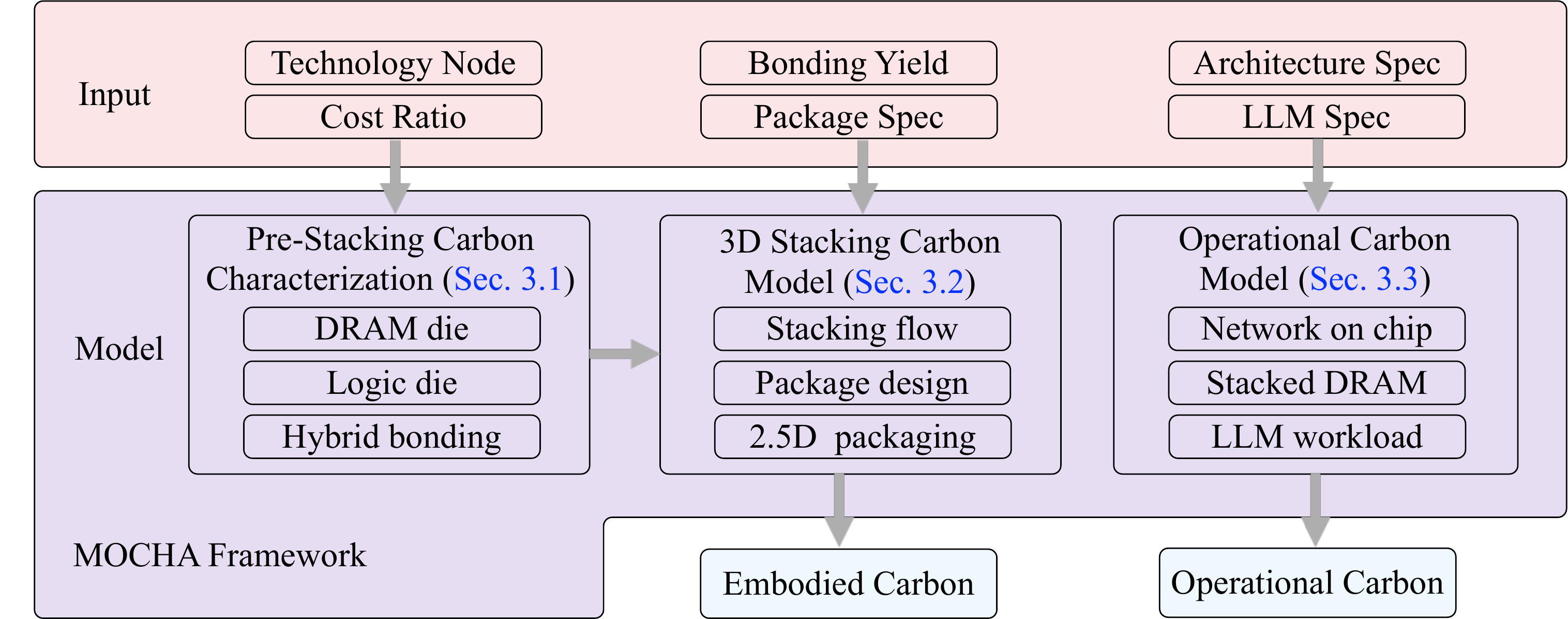}
  \caption{Overview of the MOCHA framework integrating embodied and operational carbon analysis.}
  \label{fig:figure2}
\end{figure}

\subsection{Carbon Modeling}
\label{sec:carbon_models}

Carbon modeling tools such as ACT~\cite{Arch-2022ISCA-ACT} provide effective estimates for logic and memory dies, but they do not capture the packaging and hybrid bonding steps required by advanced 3D integration.
Although ECO-CHIP~\cite{Arch-2024HPCA-ECO-Chip} introduces modeling for chiplets and diverse package designs, its treatment of 3D integration remains coarse-grained and does not distinguish among specific stacking flows.




Current frameworks like 3D-Carbon~\cite{Arch-2024DAC-3D-Carbon} and 3D-CIM Carbon~\cite{Arch-2024JESCAS-EnergyCarbon3D} only support logic-on-logic or logic-on-SRAM configurations.
They cannot model the unique manufacturing complexities of DRAM stacking. 
Furthermore, these frameworks estimate the embodied carbon of hybrid bonding using fixed constants or generic logic process data.
This abstraction is insufficient because different 3D stacking flows require different bonding processes and manufacturing effort~\cite{Fab-2024SemiAnalyis-BondingProcess}.
As a result, even designs with the same bonding pad count and the same silicon area can incur substantially different embodied carbon footprints.
Because foundries rarely disclose direct process energy measurements, a rapid method for estimating the embodied carbon of the hybrid bonding is needed.

\subsection{Operational Power Modeling for Hybrid-bonded LLM Accelerators}
\label{sec:power_models}

Recent operational power model for hybrid-bonded LLM accelerators~\cite{Arch-2025ICCAD-Tasa} primarily 
estimates the power consumption of compute units and DRAM.
This power model do not account for the NoC power consumption required for chiplet-to-chiplet communication, which represents a critical overhead in chiplet-based designs~\cite{Arch-2020JSSC-Simba}.
While chiplet analysis model like ECO-CHIP~\cite{Arch-2024HPCA-ECO-Chip} attempts to incorporate NoC overheads, they predominantly rely on scaling baseline power using generic average activity factor.
This coarse-grained scaling method fails to comprehensively model the operation power during LLM inference. 
Specifically, it cannot capture the distinct chiplet-to-chiplet traffic and NoC power variations between the compute-bound prefill phase and the memory-bound decode phase.
Therefore, a stage-aware operational power model that can accurately track the NoC power overhead is needed.

\section{MOCHA}
\label{sec:framework}



As shown in \Cref{fig:figure2}, MOCHA is a framework for carbon analysis of hybrid-bonded LLM accelerators.
It consists of an embodied carbon model and an operational carbon model.

The embodied carbon model follows a two-stage workflow.
It first characterizes the embodied carbon of individual dies.
It then integrates these results into a step-by-step 3D stacking carbon model.
This stacking model explicitly captures the manufacturing steps introduced by hybrid bonding.
It also supports multiple 3D stacking flows and a broad range of package designs like 2.5D advanced packaging.

The operational carbon model estimates runtime energy with a fine-grained power model.
This design enables MOCHA to capture workload-dependent power dissipation during inference.
MOCHA takes as input die-level embodied carbon data from IMEC characterization~\cite{Fab-2020IEDM-PPACE}.

The remainder of this section presents the framework in detail.
\Cref{sec:2d_component_char} describes the characterization of individual dies.
\Cref{sec:3d_stacking} introduces the 3D stacking carbon model.
\Cref{sec:power_model} presents the operational power model.

\subsection{Pre-Stacking Carbon Characterization}
\label{sec:2d_component_char}



This section characterizes the embodied carbon of individual dies and the hybrid bonding process before 3D integration.
We first estimate the die-level embodied carbon for logic and DRAM dies.
We then quantify the carbon emissions associated with the hybrid bonding manufacturing process.

\subsubsection{Die-Level Carbon Estimation}

The embodied carbon of a single die is derived by amortizing the wafer-level embodied carbon over the number of good dies per wafer.


We first retrieve the embodied carbon per wafer ($\myC_{\text{wafer}}$) based on the technology node for logic wafers and DRAM wafers~\cite{Fab-2020IEDM-PPACE,Fab-2023IEDM-Wafer-model}.
We then calculate the gross die count per wafer ($N_{\text{die}}$) using geometric approximation~\cite{EDA-2016ICCAD-Cost}.
The die yield ($Y_{\text{die}}$) is modeled using the negative binomial yield model.
These are defined in \Cref{eq:yield} and \Cref{eq:n_kgd}.

\begin{equation}    
    Y_{\text{die}} = Y_{\text{wafer}} \cdot \left( 1 + \frac{D_0 A_{\text{die}}}{\alpha} \right)^{-\alpha},
    \label{eq:yield}
\end{equation}

\begin{equation}
    {N_{\text{die}} =  \frac{\pi \cdot \left(\frac{\phi_{\text{wafer}}}{2}\right)^2}{A_{\text{die}}} - \frac{\pi \cdot \phi_{\text{wafer}}}{\sqrt{2 \cdot A_{\text{die}}}}},
    \label{eq:n_kgd}
\end{equation}

\noindent where $A_{\text{die}}$ represents the die area, $D_0$ denotes the defect density associated with the process node, and $\alpha$ is the cluster parameter. 

Consequently, the embodied carbon per die, denoted as $\myC_{\text{die}}$, is formulated as:

\begin{equation}
    \myC_{\text{die}} = \frac{\myC_{\text{wafer}}}{N_{\text{die}} \cdot Y_{\text{die}}}.
    \label{eq:die_carbon}
\end{equation}


\begin{figure}[t]
        \centering
        \subfloat[]{
            \includegraphics[width=0.403\linewidth]{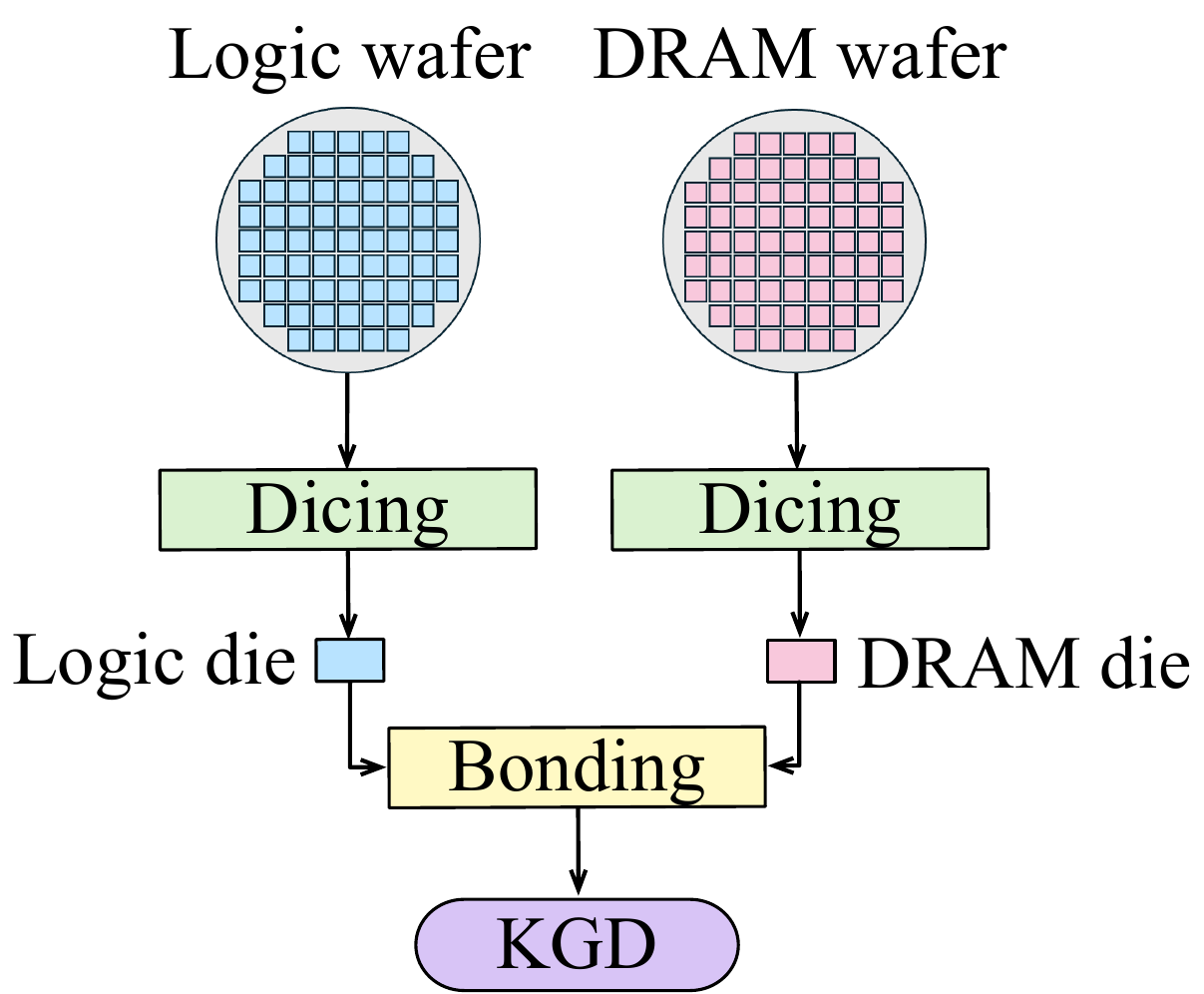}
            \label{fig:dod}
        }
        \subfloat[]{
            \includegraphics[width=0.288\linewidth]
            {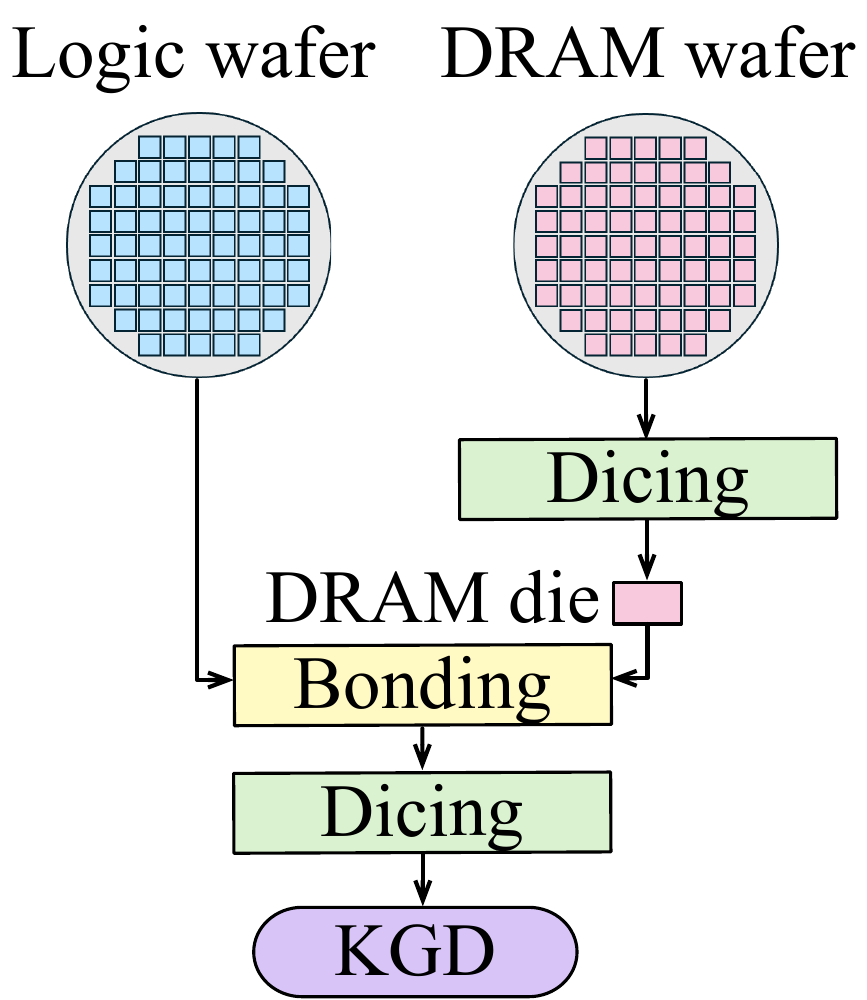}
            \label{fig:dow}
        }
        \subfloat[]{
            \includegraphics[width=0.28\linewidth]{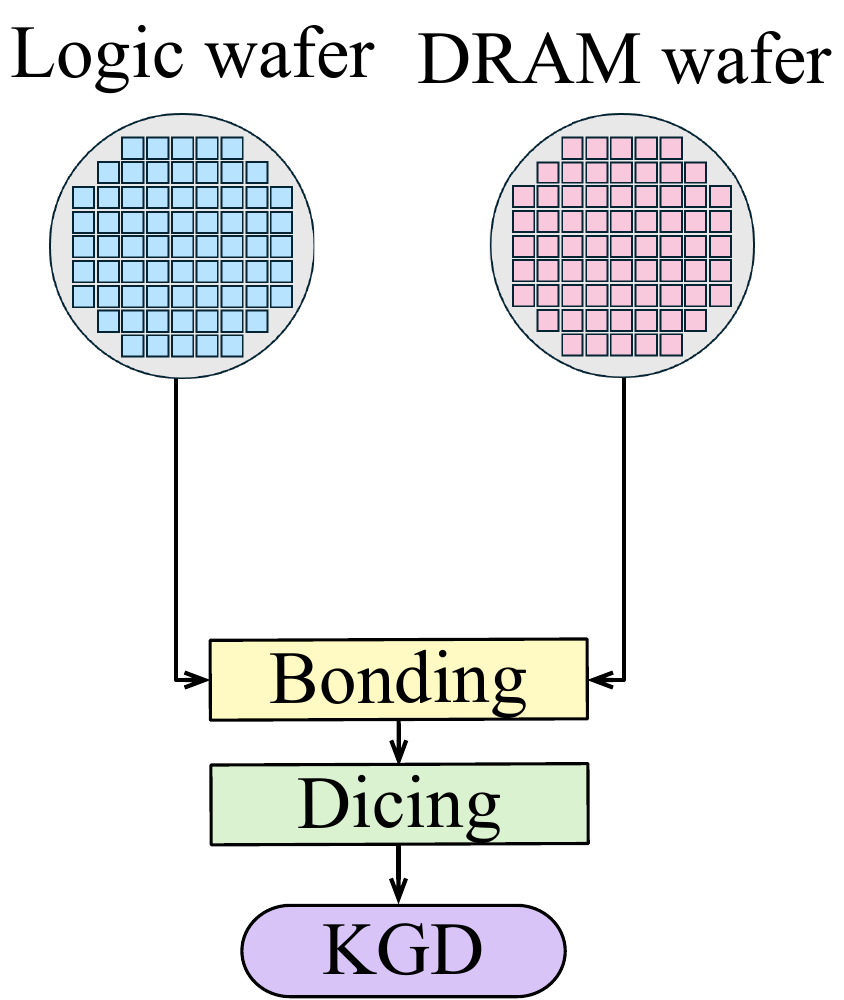}
            \label{fig:wow}
        }
        \caption{
        Overview of three hybrid bonding stacking flows: (a) DoD, (b) DoW, and (c) WoW.
        }
        \label{fig:figure_3d_stacked}

\end{figure}

\subsubsection{Hybrid Bonding Carbon}

The embodied carbon of hybrid bonding (\(\myC_{\mathrm{HB}}\)) depends on placement-and-bonding process.
During placement-and-bonding, dies or wafers are first picked and placed and subsequently bonded together.
\(\myC_{\mathrm{HB}}\) accounts for the bonding equipment energy consumption during these operations.

The equipment energy for placement-and-bonding is determined by the equipment power and total processing time.
To estimate the processing time, we adopt the group-based processing model~\cite{EDA-2023DAC-Chiplets,EDA-2025TCAD-CostModel}.
We use the placement group size $G_p$ and bonding group size $G_b$ to represent the number of die sites processed in each placement or bonding step.
For $N_t$ target die sites, the total processing time is modeled as
\begin{equation}
T_{\mathrm{P\&B}}
=
\left\lceil \frac{N_t}{G_p} \right\rceil T_{\mathrm{place}}
+
\left\lceil \frac{N_t}{G_b} \right\rceil T_{\mathrm{bond}},
\label{eq:placement_bonding_time}
\end{equation}
where $T_{\mathrm{place}}$ and $T_{\mathrm{bond}}$ denote the processing time of one placement and bonding step, respectively.

The group sizes depend on the stacking flow.
For DoD, each die is individually placed, giving $G_p=1$, while the bonding fixture supports batch bonding of eight DoD groups~\cite{Fab-2021ECTC-DoD}, giving $G_b=8$.
For DoW, dies are sequentially placed onto the base wafer and subsequently bonded at wafer-level batch, resulting in $G_p=1$ and $G_b=N_{\text{die}}$.
For WoW, placement and bonding are both performed at wafer-level batch, such that the group sizes cover all die sites on the wafer, giving $G_p=G_b=N_{\text{die}}$.
These group sizes capture the differences in manufacturing throughput across DoD, DoW, and WoW stacking.
Notably, MOCHA exposes $G_p$ and $G_b$ as user-configurable parameters that can be calibrated to specific equipment specifications and batching capabilities.

The corresponding hybrid bonding carbon is calculated as
\begin{equation}
\myC_{\mathrm{HB}}
=
P_{\mathrm{P\&B}}
\cdot
T_{\mathrm{P\&B}}
\cdot
\mathrm{CI}_{\mathrm{fab}},
\label{eq:hybrid_bonding_carbon}
\end{equation}
where $P_{\mathrm{P\&B}}$ denotes the equipment power during the placement-and-bonding steps.

\subsection{3D Stacking Carbon Model}
\label{sec:3d_stacking}

The 3D stacking carbon model characterizes three distinct hybrid bonding manufacturing flows, \textit{i.e.},~Die-on-Die (DoD), Die-on-Wafer (DoW), and Wafer-on-Wafer (WoW).
As illustrated in \Cref{fig:figure_3d_stacked}, these flows operate at different integration granularities.
They introduce a fundamental trade-off between manufacturing throughput and cumulative yield loss.

\subsubsection{Die-on-Die Stacking Flow}

In the DoD flow, multiple DRAM dies are sequentially hybrid-bonded onto a base logic die.
Before each bonding operation, both the incoming DRAM die and the underlying stack are tested to ensure functionality.
This pre-bond screening enables the exclusive use of Known Good Dies (KGDs) throughout the stacking process.
However, this approach requires sequential bonding operations, which limits manufacturing throughput.
Consider a stack comprising $n$ dies assembled sequentially using this method.
Let $\myC_{\text{DoD}}$ denote the embodied carbon per bonding process.
Let $Y_{\text{DoD}}$ represent the yield of each bonding operation.
The total embodied carbon of the resulting 3D stack ($\myC_{\text{3D}}$) is calculated as:
\begin{equation}
    \myC_{\text{3D}} = \frac{\sum_{i=1}^{n} \myC_{\text{die}_i} + (n-1)\myC_{\text{DoD}}}{\prod_{i=1}^{n-1} Y_{\text{DoD}}}.
    \label{eq:dod_carbon_expanded}
\end{equation}

The numerator aggregates the carbon of all constituent dies and bonding processes.
The denominator accounts for the cumulative yield loss from $n-1$ sequential bonding operations.

\subsubsection{Die-on-Wafer Stacking Flow}

The DoW flow operates as an iterative die-to-wafer integration process.
First, a DRAM wafer is diced into individual dies. 
These dies are tested to identify KGDs.
Selected KGDs are then hybrid-bonded onto a base logic wafer.
To construct high-bandwidth memory stacks, this bonding sequence repeats until the target layer count is achieved.
We define $\myC_{\text{DoW}}$ and $Y_{\text{DoW}}$ as the embodied carbon and yield of each DoW bonding process, respectively. 
The embodied carbon of the full stack is derived recursively.
As a result, the overall embodied carbon emission can be derived as follows:
\begin{equation}
    \myC_{\text{3D}} = \left( \frac{\myC_{\text{logic wafer}} + \myC_{\text{DoW}}}{N_{\text{logic}}} + \myC_{\text{DRAM}_{i+1}}  \right) / (Y_{\text{logic}} \cdot Y_{\text{DoW}}).
    \label{eq:dow_linear}
\end{equation}

For each subsequent DRAM layer, the cumulative carbon is updated as:
\begin{equation}
    \myC_{\text{DRAM}_{i+1}}  = \left( \frac{\myC_{\text{DRAM wafer}}/ Y_{\text{DRAM}} + \myC_{\text{DoW}}}{N_{\text{DRAM}}} + \myC_{\text{DRAM}_{i}}  \right) /  Y_{\text{DoW}},
    \label{eq:dow_linear}
\end{equation}

\noindent where $i$ ranges from $0$ to $n-2$.
The initial condition $\myC_{\text{DRAM}_{0}}$ is obtained from \Cref{eq:die_carbon}.

\subsubsection{Wafer-on-Wafer Stacking Flow}

The WoW flow constructs the 3D stack through wafer-level batch bonding.
Multiple DRAM wafers are first hybrid-bonded to form a complete DRAM wafer stack.
This DRAM wafer stack is then hybrid-bonded onto a logic wafer.
In each bonding operation, an entire wafer is bonded to another wafer in a single step.
This batch approach significantly increases manufacturing throughput compared to die-level stacking flows.
However, it precludes the use of KGD screening before bonding.

Let $\myC_{\text{WoW}}$ and $Y_{\text{WoW}}$ denote the embodied carbon and yield of each WoW bonding operation, respectively.
The total embodied carbon of the 3D stack is formulated as:
\begin{equation}
    \myC_{\text{3D}} = \left( \frac{\sum_{i=1}^{n} \myC_{\text{wafer}_i} + (n-1) \cdot \myC_{\text{WoW}}}{\min \{N_{\text{logic}}, N_{\text{DRAM}}\}}  \right) / Y',
    \label{eq:wow_carbon}
\end{equation}

\noindent where the cumulative yield $Y'$ is defined as:

\begin{equation}
    Y' = Y_{\text{logic}} \cdot Y_{\text{DRAM}} \cdot \prod_{i=1}^{n-1} Y_{\text{WoW}}.
    \label{eq:wow_yield}
\end{equation}

\noindent Note that $Y'$ excludes the product of individual DRAM yields, denoted as $\prod_{i=1}^{n-1} Y_{\text{DRAM}}$.
This formulation assumes that defect patterns across stacked wafers are predominantly systematic with negligible random variation.

\subsubsection{2.5D Packaging Model}


The final stage of the embodied carbon analysis models the 2.5D packaging assembly. 

The total package carbon $\myC_{\text{package}}$ aggregates the carbon of packaging materials, the interposer, the substrate, and the 3D stacks.
It is formulated as:

\begin{equation}
\begin{split}
    \myC_{\text{package}} = \, & \myC_{\text{raw package}} + \myC_{\text{interposer}} \cdot \left(\frac{1}{Y_1 \cdot Y_2^{n_{\text{chiplet}}} \cdot Y_3} - 1\right) + \\
    & \myC_{\text{substrate}} \cdot \left(\frac{1}{Y_3} - 1\right) + \myC_{\text{3D}} \cdot \left(\frac{1}{Y_2^{n_{\text{chiplet}}} \cdot Y_3} - 1\right),
\end{split}
\label{eq:package_carbon}
\end{equation}

\noindent where $Y_1$ represents the fabrication yield of the interposer or bridge structure. 
$Y_2$ denotes the bonding yield of active chips to the interposer.
$Y_3$ signifies the bonding yield of the interposer.
$n_{\text{chiplet}}$ is the number of chiplets in a single package.

Unlike monolithic designs, chiplet-based architectures inherently introduce multiplicative yield loss during 2.5D packaging.
Integrating multiple chiplets requires multiple successful bonding operations.
Stacking multiple DRAM layers further compounds this penalty through additional bonding yield terms.


For Multi-Chip Module (MCM) architectures without silicon interposers, the model simplifies by excluding the interposer carbon contribution.
Correspondingly, we set the interposer bonding yield ($Y_3$) to 1.

The embodied carbon values for the interposer ($\myC_{\text{interposer}}$) and substrate ($\myC_{\text{substrate}}$) are adopted from 3D-Carbon~\cite{Arch-2024DAC-3D-Carbon}.

\subsection{Operational Carbon Model}
\label{sec:power_model}

Operational carbon is determined by operational power over chip operation time and power grid carbon intensity.
As discussed in \Cref{sec:power_models}, existing methods cannot model NoC power with sufficient fidelity for hybrid-bonded LLM accelerators.
Most prior studies~\cite{Arch-2025ICCAD-Tasa, Arch-2024HPCA-ECO-Chip} either estimate only compute and DRAM power or treat NoC overhead with coarse scaling factors.
As a result, they cannot capture how chiplet-to-chiplet traffic and the associated NoC power vary between the prefill and decode stages.
This limitation is critical for LLM inference because these two stages exhibit distinct communication patterns and resource demands.
To address this gap, we build a stage-aware operational power model.

For each inference stage $\phi \in \{\text{prefill}, \text{decode}\}$, we decompose total power into compute, memory, and NoC components.



\begin{equation}
    P_{\text{total}}^{(\phi)} = P_{\text{comp}}^{(\phi)} + P_{\text{mem}}^{(\phi)} + P_{\text{noc}}^{(\phi)}.
\end{equation}
\noindent Here, $P_{\text{comp}}^{(\phi)}$ denotes the compute power of the processing elements (PEs, \Cref{fig:3d-accelerator}) in stage $\phi$.
This term is determined by the switching activity of the logic die during that stage.
$P_{\text{mem}}^{(\phi)}$ denotes the stacked DRAM power.
$P_{\text{noc}}^{(\phi)}$ denotes the chiplet-to-chiplet communication power.
This decomposition isolates the three dominant runtime power sources.
Based on this stage decomposition, the total operational carbon is computed by integrating stage-specific power against grid carbon intensity over the execution time of each stage.
\begin{equation}
    \myC_{\text{operational}} = \sum_{\phi} \int_{t \in T_{\phi}} CI_{\text{operational}}(t) \cdot P_{\text{total}}^{(\phi)} \, dt,
\end{equation}
\noindent where $T_{\phi}$ denotes the duration of stage $\phi$.
This formulation preserves the distinction between prefill and decode.
It also allows the model to use either instantaneous or averaged grid carbon intensity.






For the NoC, power is driven by stage-dependent traffic volume.
For stage $\phi$, NoC power is defined as
\begin{equation}
    P_{\text{noc}}^{(\phi)} =  \frac{\mathcal{D}_{e}^{(\phi)}}{\text{BW}_{e} \cdot T_{\phi}}  \cdot \rho_{e} \cdot \text{BW}_{e},
\end{equation}
\noindent where $\mathcal{D}_{e}^{(\phi)}$ denotes the data volume transmitted on link $e$ during stage $\phi$, $\text{BW}_{e}$ is the peak NoC bandwidth of that link, and $\rho_{e}$ represents the link energy per bit.
The term $\frac{\mathcal{D}_{e}^{(\phi)}}{\text{BW}_{e}}$ gives the transmission time required by the traffic on link $e$ during that stage.
Dividing this quantity by $T_{\phi}$ yields the fraction of the stage during which the link is active.
The resulting expression therefore captures how stage-specific communication demand translates into NoC power.

For stacked DRAM, we adopt a first-order bandwidth-based formulation.
This formulation reflects that stage-dependent DRAM power is primarily governed by effective memory bandwidth demand~\cite{Arch-2023VLSITechandCir-Stacked-eDRAM}.
The stage-specific memory power is refined as
\begin{equation}
    P_{\text{mem}}^{(\phi)} = E_{\text{bit}} \cdot \text{BW}_{\text{peak}} \cdot \mu_{\text{bw}}^{(\phi)},
\end{equation}

\noindent where $E_{\text{bit}}$ is the energy cost per bit for 3D stacked DRAM, and $\mu_{\text{bw}}^{(\phi)}$ reflects the effective bandwidth utilization in stage $\phi$.

Together, these terms capture the shift in power composition across inference stages.
The prefill stage places greater emphasis on compute activity.
The decode stage places greater pressure on memory accesses and chiplet-to-chiplet communication.
This model therefore provides a more faithful basis for operational carbon analysis across package designs and LLM workloads.

\section{Experiments}
\label{sec:experiments}


This section evaluates MOCHA from two perspectives.
We first examine embodied carbon across package designs and 3D stacking flows (\Cref{sec:3d_stacking}).
We then analyze operational carbon under representative LLM inference workloads.
\Cref{sec:setup} describes the experimental setup.
\Cref{sec:embodied_analysis} presents the embodied carbon analysis.
\Cref{sec:operational_analysis} studies the operational carbon results.

\subsection{Experimental Setup}
\label{sec:setup}
\textbf{Architecture Configuration:} We implement the performance model for MOCHA by adapting Calculon~\cite{Sys-2023SC-Calculon}.
We derive architectural parameters, calibrate, and validate MOCHA with in-house data.
Specifically, we model an LLM accelerator with a logic die area of $32 \times 25\,\text{mm}^2$.
The DRAM dies have nearly the same area.
The design employs a 4-Hi DRAM stack and provides a total memory capacity of 64\,GB. The architecture contains 16 PEs connected by a proprietary NoC.
Its peak throughput reaches 786\,TFLOPS at FP8 precision.
We evaluate four package designs, including monolithic, 3D chiplet, 3.5D CoWoS, and 3.5D EMIB.
Their achievable bisection bandwidths are 1.5 TB/s, 255.0 GB/s, 1.1 TB/s, and 1.0 TB/s, respectively. We further model three 3D stacking flows (\Cref{sec:3d_stacking}), including DoD, DoW, and WoW.
The bonding-related power and time parameters are adopted from~\cite{Fab-2024SemiAnalyis-BondingProcess,Misc-SUSS-SB6-8-Gen2}.
The bonding yield is assumed at $0.95$~\cite{Fab-2022ICEP-Cost-Yield}.

\textbf{Fabrication assumptions:} The logic die is implemented in the TSMC N5 process node.
The DRAM dies use the $1\gamma$ node.
For package designs with a silicon interposer, we assume a 65\,nm process and adopt the corresponding embodied carbon data from IMEC NetZero~\cite{Fab-2020IEDM-PPACE}.
For both $CI_{\text{fab}}$ and $CI_{\text{operational}}$, we use the Taiwan grid carbon intensity of 583 g CO$_2$e/kWh.



\subsection{Embodied Carbon Analysis}
\label{sec:embodied_analysis}

\textbf{Takeaway 1:} \textit{For monolithic designs with low individual die yields, DoD flow is optimal because it exclusively stacks KGD. 
Conversely, WoW is superior for high die yield chiplet designs because its bonding process at wafer-scale minimizes the embodied carbon per bonding operation.}


\begin{figure}[t]
  \centering
  \includegraphics[width=1\linewidth]{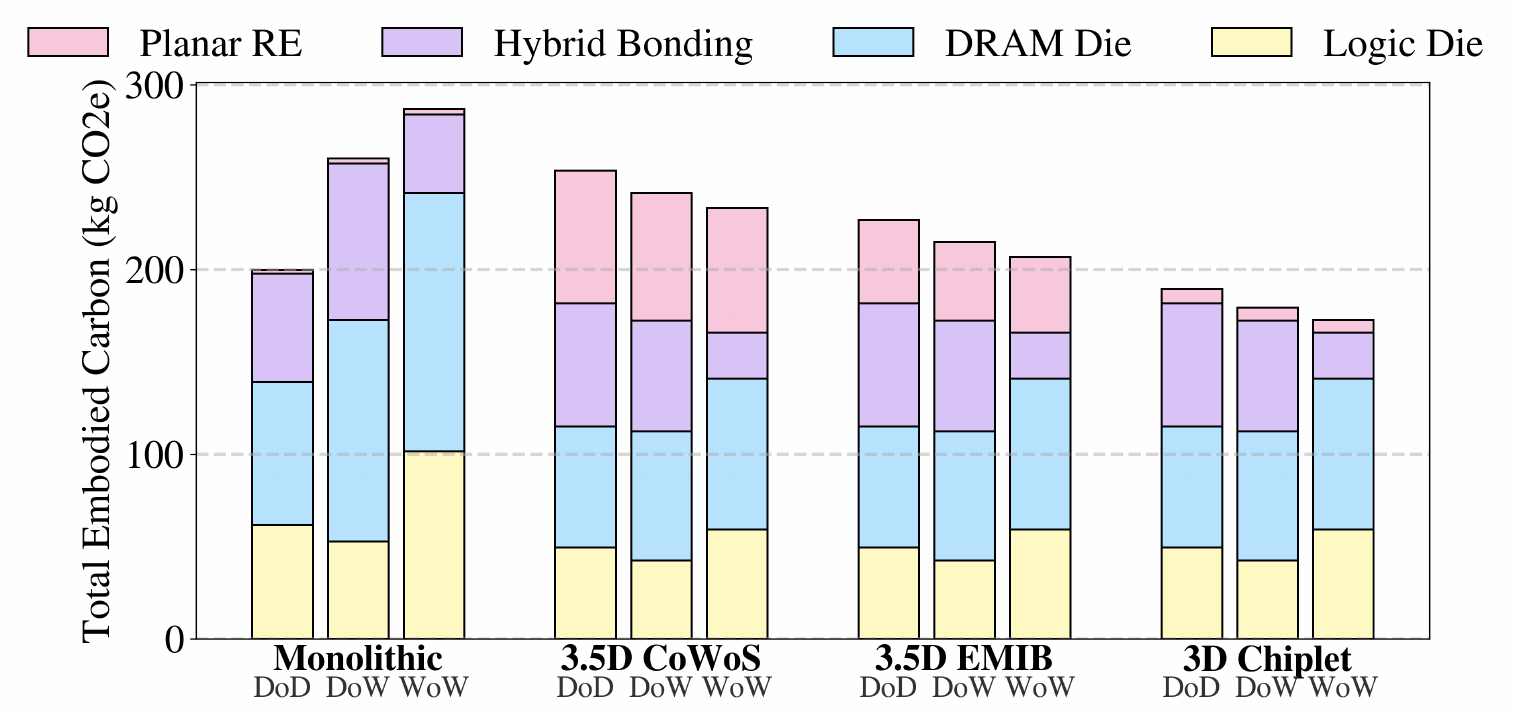}
  \caption{Total embodied carbon breakdown across different package designs and stacking flows.}
  \label{fig:figure4}
\end{figure}

Figure~\ref{fig:figure4} illustrates the total embodied carbon breakdown across various package designs and stacking flows.
Under identical stacking flows, the 3D chiplet design achieves up to a 39.8$\%$ carbon reduction compared to the monolithic design. 
This reduction occurs because smaller chiplets provide higher individual die yields. 
As shown in Equation~\ref{eq:package_carbon}, integrating many chiplets does incur a multiplicative yield penalty during 2.5D packaging. 
However, the carbon savings from the improved individual die yields far outweigh this packaging penalty.

The optimal stacking flow depends on the individual die yield.
For monolithic designs with low die yields, DoD produces the lowest carbon emissions. 
This flow avoids compounding yield losses by stacking only KGDs.
Conversely, WoW is the superior choice for 3D chiplet designs. 
Chiplets have high die yields, making multiplicative yield loss a minor factor.
Therefore, the WoW flow becomes optimal because it minimizes the carbon overhead of the bonding process.

Finally, 3.5D designs introduce substantial embodied carbon overheads depending on the packaging techniques. 
The planar manufacturing for a 3.5D CoWoS design generates an average of 71.5 kg CO$_2$e per chip. 
In contrast, a 3.5D EMIB design reduces this overhead to 45.1 kg CO$_2$e. 
This significant reduction is due to smaller local silicon bridge area in EMIB.

\subsection{Operational Power Analysis}
\label{sec:operational_analysis}
\textbf{Takeaway 2:} \textit{The 3D chiplet design achieves the lowest operational power.
Furthermore, the operational power distribution shifts across inference stages.
Compared to the prefill stage, the memory-bound decode stage throttles compute power, yet drives a substantial surge in NoC power to support massive chiplet-to-chiplet data transmission.}

\begin{figure}[t]
    \centering
    \includegraphics[width=0.95\linewidth]{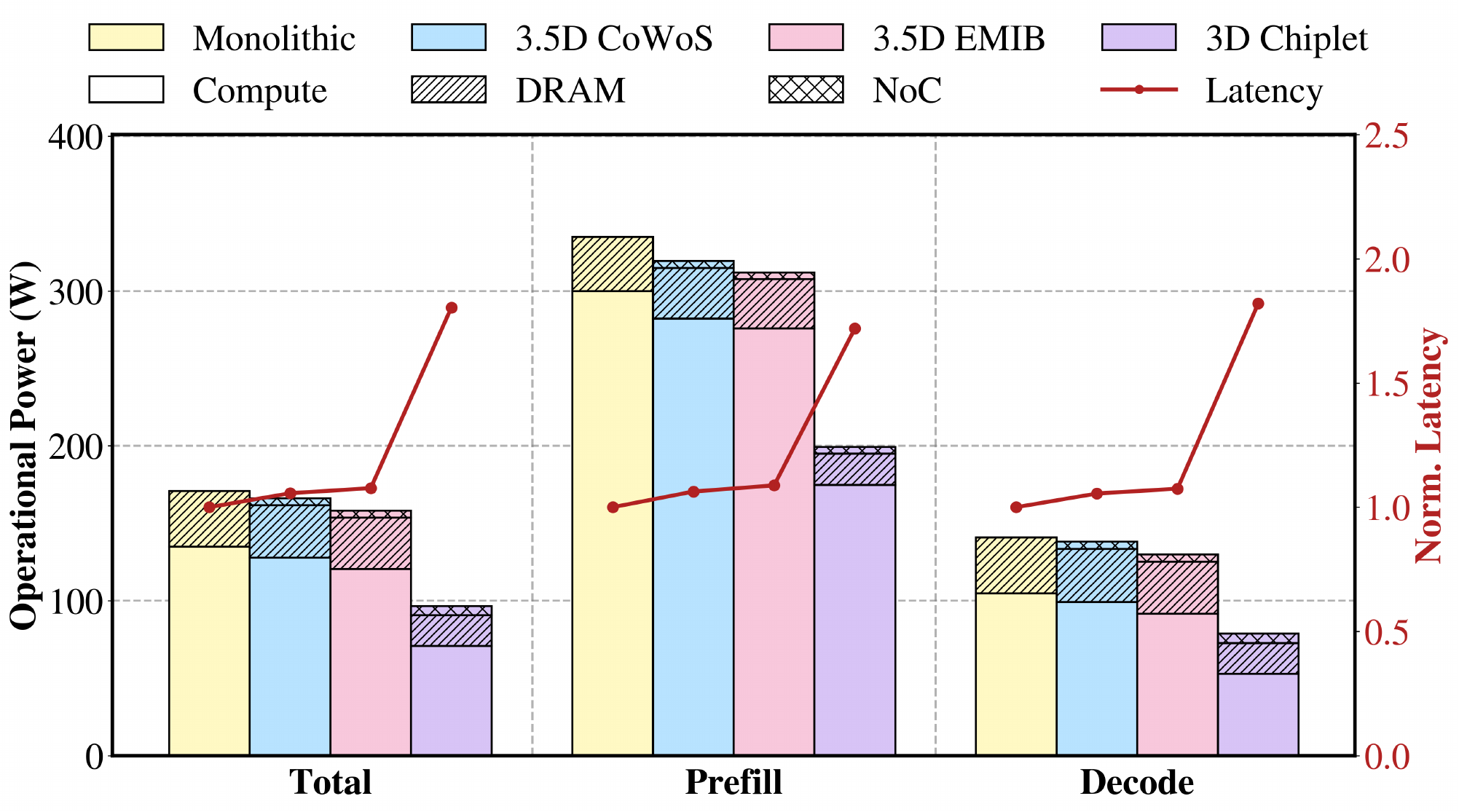}   
    \caption{Operational power breakdown and normalized latency across different package designs during LLM inference. The figure shows compute, DRAM, and NoC power across prefill, decode, and total phases.}
    \label{fig:figure5}
\end{figure}

\Cref{fig:figure5} presents the operational power breakdown and normalized latency across the four package designs under an identical workload.
We summarize three key observations.

First, compute units dominate the total operational power across all designs, whereas the NoC contributes less than 7\%.


Second, different designs achieve divergent trade-offs between operational power and latency.
The monolithic design establishes the baseline with the highest operational power (170.9 W) but the lowest total latency, benefiting from highly efficient compute utilization.
The 3.5D CoWoS and EMIB designs achieve moderate power reductions to 166.3 W and 158.2 W, respectively, with only slight latency penalties of 5.6\% and 7.7\%.
In contrast, the 3D chiplet design achieves the largest power reduction of 43.5\%, but suffers a severe 80.4\% latency degradation.
This extreme trade-off stems from limited chiplet-to-chiplet bandwidth, which constrains communication between chiplets and underutilizes compute resources.


Third, the operational power distribution exhibits a stark contrast between the prefill and decode stages.
The decode stage is memory-bound.
This memory-bound nature leads to low compute utilization, which reduces compute power compared to the prefill stage.
Conversely, the decode stage requires substantially larger chiplet-to-chiplet data transmission.
This demand elevates NoC power consumption relative to the prefill stage.

\section{Case Study}
\label{sec:case study}
This section evaluates the trade-off between latency and carbon footprint using the Total Carbon Delay Product (tCDP) metric~\cite{Arch-2025HPCA-CORDOBA}.
The tCDP is defined as the product of the chip's total lifecycle carbon and the execution time of a target workload.
A lower tCDP indicates that the chip achieves a better balance between performance and sustainability.


We conduct the case study under the DoW stacking flow.
We target two representative LLM workloads.
The first is Llama3 8B deployed on a single chip.
The second is Llama3 405B deployed on an 8-chip scale-up system.
For the scale-up system, we use Tensor Parallelism with $TP=4$ and Pipeline Parallelism with $PP=2$.
The peer-to-peer bandwidth is set to $800\,\text{GB/s}$.
We further consider two sequence lengths.
The short context uses $128/128$ tokens for input and output.
The long context uses $768/7168$ tokens.

\begin{figure}[!tb]
  \centering
  \includegraphics[width=1\linewidth]{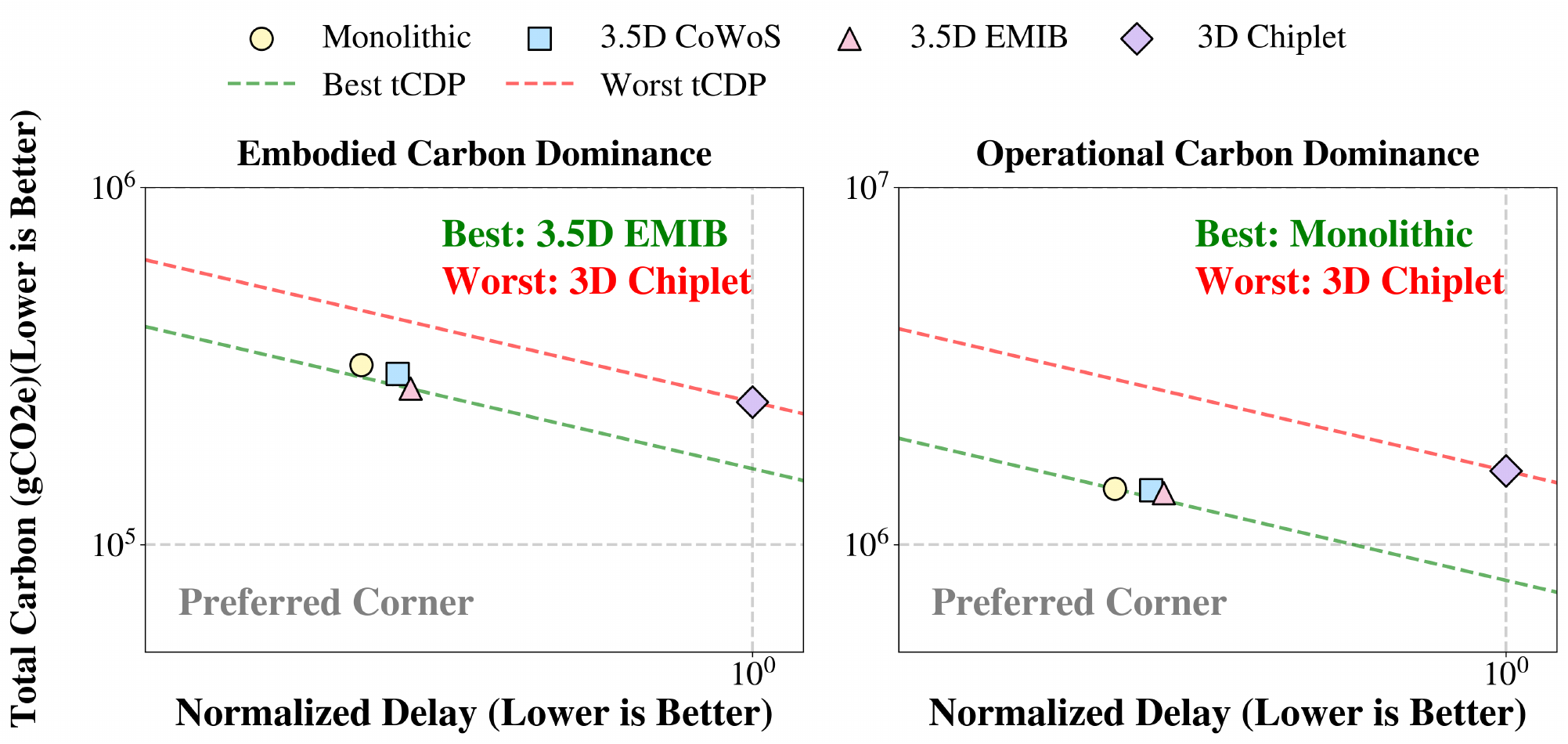}
  \caption{The tCDP results for the Llama3 8B model on a single chip with short input/output sequences ($128/128$ tokens). The left figure evaluates the embodied carbon dominant scenario ($80\%$). The right figure evaluates the operational carbon dominant scenario ($90\%$).}
  \label{fig:figure6}
\end{figure}


    

We examine two deployment scenarios with distinct operational characteristics.
The first scenario is \textit{embodied carbon dominant}.
This scenario represents edge computing or intermittent inference tasks.
The chip serves a moderate number of inference requests over its lifetime.
Manufacturing emissions are not effectively amortized over this period.
Embodied carbon therefore dominates the total lifecycle carbon.
We set the embodied carbon share to approximately $90\%$.
The second scenario is \textit{operational carbon dominant}.
This scenario represents a datacenter environment where chips operate under high utilization.
The chip operates under heavy load and serves a large number of inference requests over its lifetime.
Operational carbon therefore dominates the total carbon footprint.
We set the operational carbon share to approximately $80\%$.


The remainder of this section is organized as follows.
\Cref{sec:secneario analy} analyzes architectural trade-offs under the two carbon dominant scenarios.
\Cref{sec:workload analy} studies the impact of sequence length.
\Cref{sec:DRAM layer} explores the optimal number of DRAM layers.

\subsection{Scenario Analysis}
\label{sec:secneario analy}

\textbf{Takeaway 3}. \textit{In the embodied carbon dominant scenario, the 3.5D EMIB design achieves the lowest tCDP.
The optimal architecture must jointly consider die yield, packaging technology, and performance.
In the operational carbon dominant scenario, the monolithic design achieves the lowest tCDP.
It minimizes latency and maximizes energy efficiency by eliminating chiplet communication overhead.
}

\Cref{fig:figure6} presents the tCDP result for the Llama3 8B model under short sequences. 
The two scenarios show fundamentally different architectural preferences.



In the embodied carbon dominant scenario, the 3.5D EMIB design achieves a 1.53$\times$ tCDP improvement relative to the baseline. 
This superior tCDP is driven by a dual architectural advantage. 
First, the 3.5D design exploits the higher die yield of smaller chiplets.
This reduces embodied carbon relative to the monolithic design.
At the same time, it maintains much lower latency than the 3D chiplet design.
Second, the EMIB packaging significantly reduces the carbon footprint by replacing silicon interposers with smaller localized bridges. 
Together, these factors maximize overall carbon efficiency for 3.5D EMIB.

In the operational carbon dominant scenario, the benefits of high bisection bandwidth and superior energy efficiency become the governing factors for the tCDP.
Under these specific conditions, the monolithic design establishes clear superiority. 
By eliminating the chiplet-to-chiplet communication overhead, it minimizes latency and maximizes energy efficiency to consistently achieve the lowest tCDP across all evaluated workloads.

\begin{figure}[t]
  \centering
  \includegraphics[width=1\linewidth]{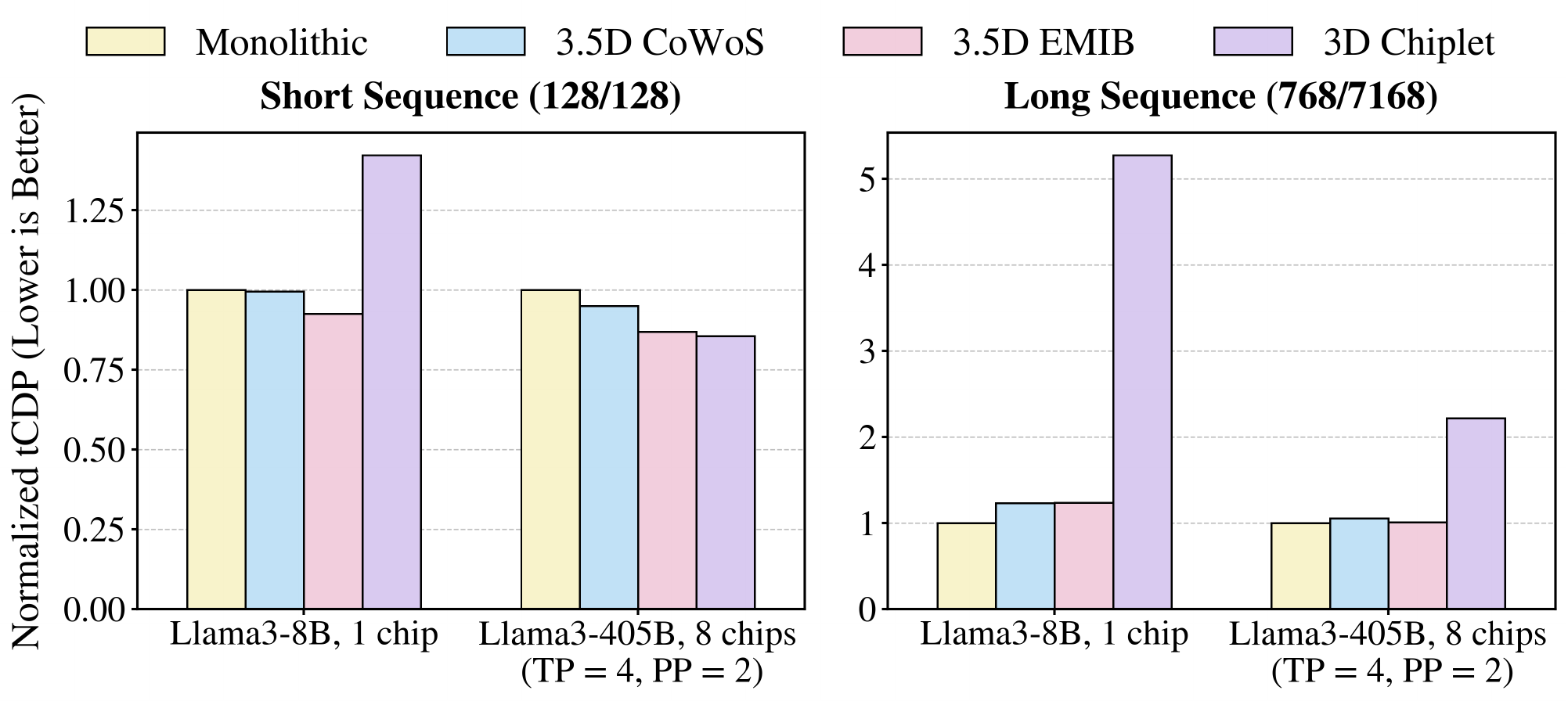}
  \caption{The tCDP results across different sequence lengths in embodied carbon dominant scenario. The left figure illustrates the short sequence result for Llama3 8B and 405B, while the right figure shows the long sequence result. The notation $768/7168$ denotes input/output sequence lengths of 768 and 7168 tokens, respectively.}
  \label{fig:figure7}
\end{figure}

\subsection{Workload Analysis}
\label{sec:workload analy}

\textbf{Takeaway 4:} \textit{For long-sequence workloads, the monolithic design achieves lower tCDP than chiplet designs.
The latency reduction from eliminating chiplet-to-chiplet communication outweighs the embodied carbon penalty.
This results in tCDP improvements of up to $5.28\times$.}


As shown in \Cref{fig:figure7}, we further analyze the architectural trade-offs within the embodied carbon dominant scenario across different sequence lengths.





For short-sequence workloads on the Llama3 405B model, the 3D chiplet design delivers a tCDP advantage of up to $1.17\times$. 
This advantage comes from minimizing embodied carbon emissions without causing substantial performance degradation.
Conversely, for long-sequence workloads, chiplet-to-chiplet bandwidth limitations severely degrade latency. 
Consequently, the monolithic design consistently achieves the lowest tCDP regardless of model size. 
Its latency superiority fundamentally outweighs the embodied carbon benefits of chipletization.
Specifically, it delivers a massive tCDP improvement of up to $5.28\times$ for Llama3 8B and maintaining a significant $2.25\times$ advantage for Llama3 405B.


\subsection{More number of DRAM layers}
\label{sec:DRAM layer}

\textbf{Takeaway 5:} \textit{The additional multiplicative yield loss from bonding process introduces bonding embodied carbon overhead that increases rapidly with the number of DRAM layers. 
Beyond 4-Hi, this bonding overhead becomes a major contributor to the embodied carbon footprint.}




\begin{figure}[t]
  \centering
  \includegraphics[width=1\linewidth]{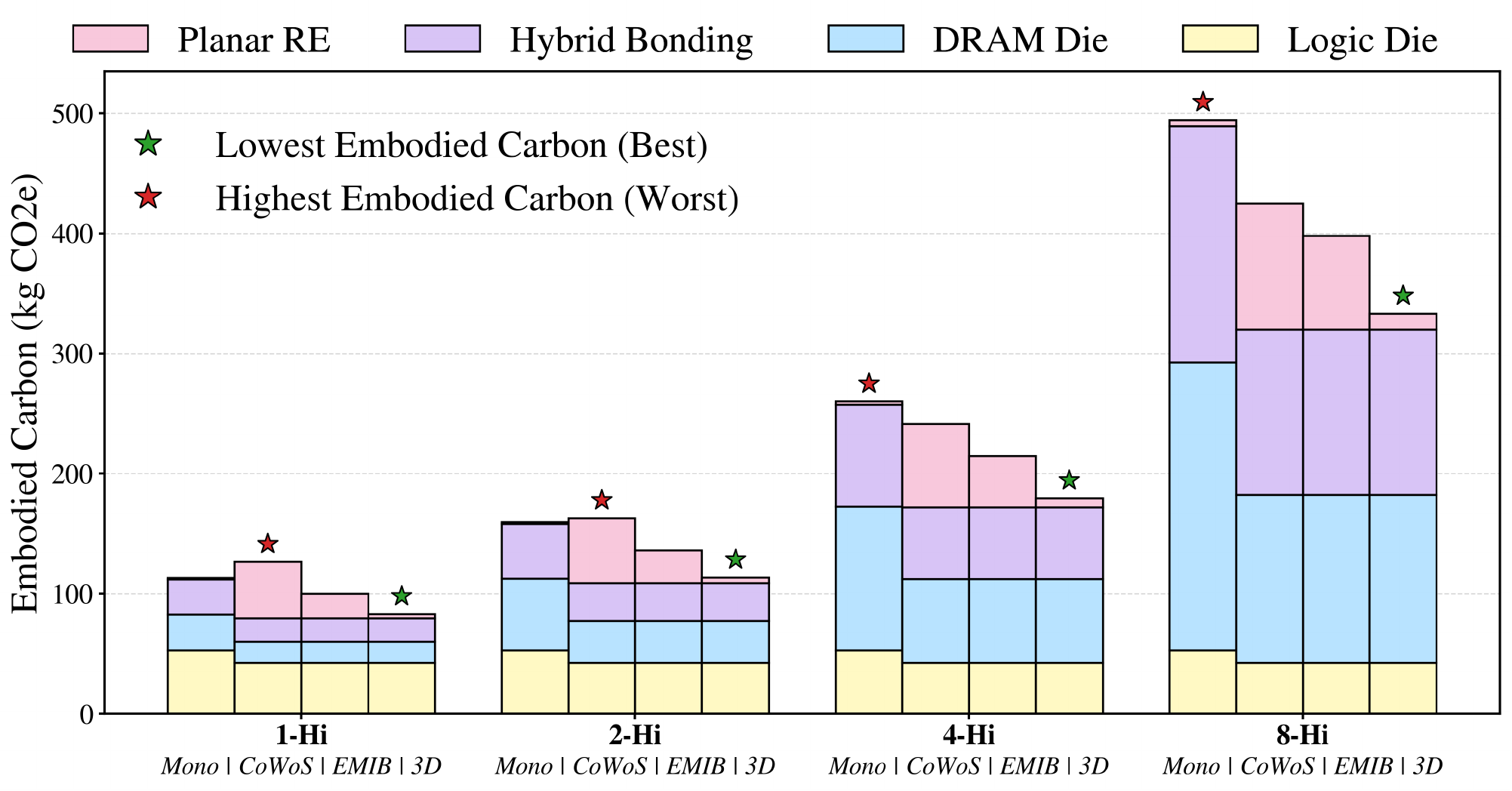}
  \caption{Total embodied carbon breakdown for different number of DRAM layers and different package designs.}
  \label{fig:figure8}
\end{figure}

\Cref{fig:figure8} illustrates the embodied carbon as the number of DRAM layers scales from 1-Hi to 8-Hi.
The 3D chiplet design consistently maintains the lowest embodied carbon.
This advantage comes from its minimal packaging overhead and the high die yield of smaller chiplets.




For 1-Hi and 2-Hi configurations, the 3.5D CoWoS design shows the highest embodied carbon.
The large silicon interposer dominates the carbon footprint.
As the number of layers increases to 4-Hi and 8-Hi, a trend reversal occurs.
The monolithic design overtakes 3.5D CoWoS and incurs the highest embodied carbon.
The reason is that deeper stacking introduces multiplicative yield loss from bonding.
This loss heavily penalizes the monolithic design.
The bonding overhead therefore becomes a major component of the total embodied carbon footprint.
For future architectures with more than 8-Hi stacks, improving bonding yield and reducing bonding embodied carbon are therefore essential for sustainability.



\noindent \textbf{Takeaway 6:} \textit{Taking 4-Hi as the baseline, increasing the number of DRAM layers to 8-Hi worsens the tCDP.
Conversely, reducing the number of DRAM layers to 2-Hi significantly lowers embodied carbon. For workloads with long input or output sequences, this reduction causes minimal performance degradation. As a result, 2-Hi achieves the optimal tCDP.}

\begin{figure}[t]
  \centering
  \includegraphics[width=1\linewidth]{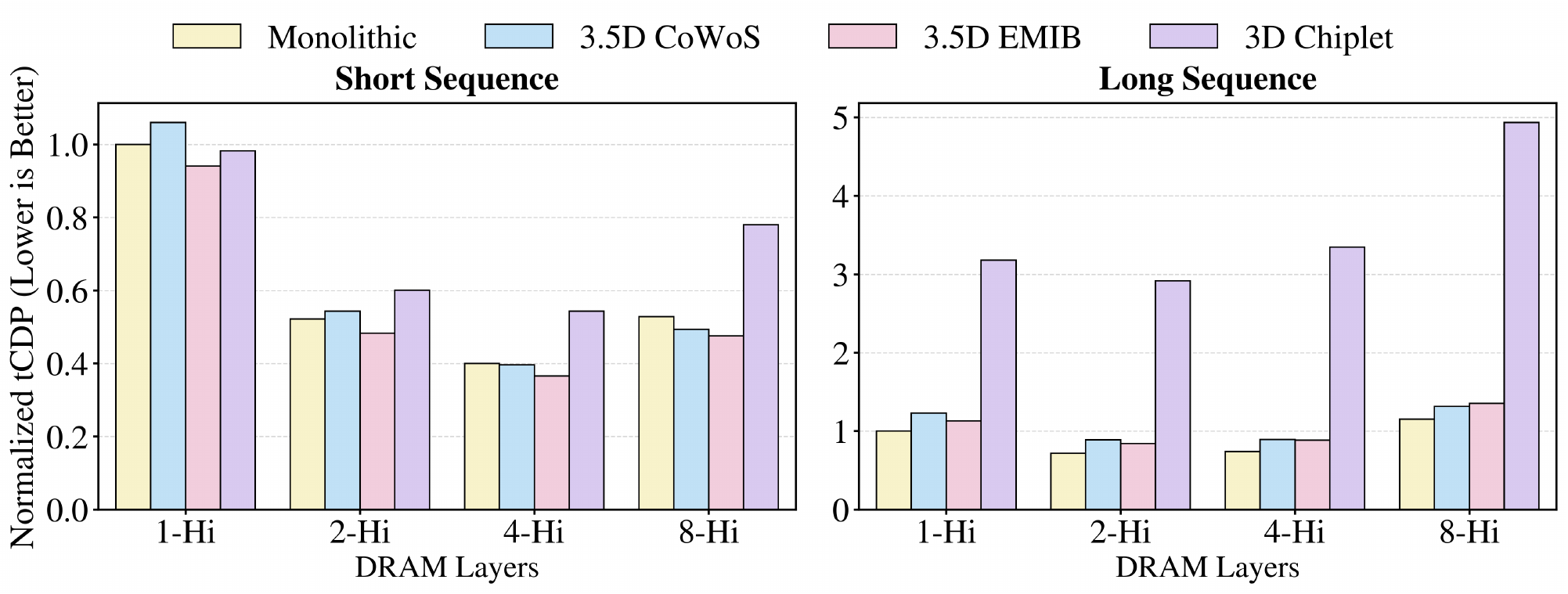}
  \caption{The tCDP result across different number of DRAM layers and package designs in embodied carbon dominant scenario. The left plot illustrates the result for short sequence workloads, while the right plot shows the  results for long sequence workloads.}
  \label{fig:figure9}
\end{figure}

\Cref{fig:figure9} illustrates the tCDP for different number of DRAM layers and package designs in the embodied carbon dominant scenario, specifically focusing on the Llama3 8B model evaluated in a single chip.
The aggregate memory bandwidth increases proportionally with the number of DRAM layers, delivering 2.4 TB/s, 4.8 TB/s, 9.6 TB/s, and 19.2 TB/s for the 1-Hi, 2-Hi, 4-Hi, and 8-Hi configurations, respectively. 
Using the 4-Hi DRAM as the baseline, we investigate the architectural impact of the number of DRAM layers.

Regardless of the workload, increasing the number of DRAM layers to an 8-Hi strictly degrades carbon efficiency.
Compared to the 4-Hi baseline, the 8-Hi configuration worsens the tCDP by an average of 54.5\%. 
This severe degradation occurs because the massive embodied carbon emissions completely eclipse any marginal latency reductions achieved during inference.

Conversely, reducing the number of DRAM layers reveals a stark architectural divergence depending on sequence length. 
For short-sequence workloads, reducing the number of DRAM layers below the 4-Hi baseline provides no sustainability benefit. 
For long-sequence workloads, reducing the number of DRAM layers to a conservative 2-Hi yields an average tCDP improvement of 12.8\% relative to the 4-Hi baseline. 
This improvement is achieved because the 2-Hi configuration lowers embodied carbon without significant performance degradation.

Beyond number of DRAM layers, the optimal package design directly depends on the sequence length.
In short sequence workload, the 3.5D EMIB design consistently achieves the lowest tCDP for all number of DRAM layers, demonstrating its superior carbon efficiency. 
Conversely, for long sequence workload, as the number of DRAM layers increases, the 3D Chiplet design suffers a severe tCDP degradation, worsening from 3.18$\times$ to 4.93$\times$. 
By comparison, the monolithic design consistently maintains the lowest tCDP for different number of DRAM layers, achieving values as low as 0.72$\times$.
\section{Conclusion}
\label{sec:conclu}
In this paper, we present MOCHA, a carbon modeling framework for hybrid-bonded LLM accelerators. 
MOCHA enables embodied carbon estimation across diverse stacking flows and package designs, while incorporating a stage-aware power model to capture power variations across prefill and decode phases.
Experiments demonstrate that 3D chiplet designs reduce embodied carbon by up to 39.8$\%$ compared to baseline. 
Furthermore, carbon-efficient optimizations improve the tCDP by 1.53$\times$ for short-sequence and 5.28$\times$ for long-sequence across LLM workloads.


\newpage
\bibliographystyle{ACM-Reference-Format}
\bibliography{refs/top,refs/arch,refs/sys,refs/ml,refs/theory,refs/eda,refs/fab,refs/misc,refs/reference}

\end{document}